\documentclass[11pt,reqno]{amsart}
\usepackage[letterpaper,margin=1.2in]{geometry}
\usepackage{amssymb,mathtools}
\usepackage{xcolor}
\usepackage[T1]{fontenc}
\usepackage{lmodern}
\usepackage[expansion=false]{microtype}
\usepackage[colorlinks=true,linkcolor=blue!45!black,citecolor=blue!45!black,urlcolor=blue!45!black]{hyperref}
\hypersetup{pdftitle={An FPRAS for counting no-broken-circuit bases via weighted flags},
  pdfauthor={Marcelo Arenas, Mar\'ia Alejandra Schild}}

\newtheorem{theorem}{Theorem}[section]
\newtheorem{proposition}[theorem]{Proposition}
\newtheorem{corollary}[theorem]{Corollary}
\newtheorem{lemma}[theorem]{Lemma}
\numberwithin{equation}{section}
\newcommand{\R}{\mathbb{R}}
\newcommand{\Ex}{\mathbb{E}}
\newcommand{\Pb}{\mathbb{P}}
\DeclareMathOperator{\Var}{Var}
\DeclareMathOperator{\cl}{cl}
\DeclareMathOperator{\rk}{rk}
\DeclareMathOperator{\cone}{cone}
\DeclareMathOperator{\Fl}{Fl}
\newcommand{\one}{\mathbf{1}}
\newcommand{\cZ}{\mathcal{Z}}
\newcommand{\TV}{\mathrm{TV}}
\newcommand{\eps}{\varepsilon}
\newcommand{\hG}{\widehat{G}}
\newcommand{\abs}[1]{\lvert #1\rvert}
\newcommand{\norm}[1]{\lVert #1\rVert}
\newcommand{\ip}[2]{\langle #1,#2\rangle}

\begin{document}

\title[Counting no-broken-circuit bases]{An FPRAS for counting no-broken-circuit bases\\ via weighted flags}
\author{Marcelo Arenas}
\author{Mar\'ia Alejandra Schild}
\address{Universidad Cat\'olica de Chile and IMFD Chile}

\begin{abstract}
We give a fully polynomial randomized approximation scheme for counting
the no-broken-circuit bases of a matroid given by an independence oracle.
As a corollary, we obtain a fully polynomial randomized approximation
scheme for counting the acyclic orientations of an undirected graph.
We use the weighted down-up walk on complete flags of flats proposed
by Leake, Lindberg and Oveis Gharan (FOCS~2025). For every loopless matroid $M$
of rank at least two on a set $E$ of $m$ elements, we prove that
this walk mixes in time polynomial in $m$.
\end{abstract}
\maketitle

\section{Introduction}\label{sec:intro}

Let $M$ be a matroid with ground set $E$, let $m=|E|$, and fix a total
order on $E$. A \emph{circuit} is an inclusion-minimal dependent set. A
\emph{broken circuit} is obtained from a circuit by removing its least
element. A \emph{no-broken-circuit basis}, or \emph{NBC basis}, is a
basis of $M$ that contains no broken circuit. Write $b(M)$ for the
number of NBC bases of $M$.

The NBC bases depend on the order in general, but their number does
not. For example, if $E$ is a circuit, the bases are the sets
$E\setminus\{e\}$ for $e\in E$. Exactly one of them, $E\setminus\{\min
E\}$, is excluded, so $b(M)=m-1$ for every order. In general, $b(M)$
is the absolute value of the constant term of the characteristic
polynomial of $M$~\cite{Rota64}. We prove this identity in
Section~\ref{sec:flags}.

\subsection{Counting NBC bases and acyclic orientations}
We are given an enumeration of $E$ and an \emph{independence oracle}
for $M$ that indicates whether a given $S\subseteq E$ is independent.
The enumeration may differ from the order defining broken circuits.
For relative error $0<\eps\le1$, both algorithms take the integer
$a=\lceil1/\eps\rceil$ as input (Section~\ref{ss:time}).

\begin{theorem}\label{thm:fpras}
There is a fully polynomial randomized approximation scheme (FPRAS)
for the problem of counting the no-broken-circuit bases of a matroid
given by an independence oracle. More precisely, given a matroid $M$
on a set $E$ of $m$ elements and $0<\eps\le1$, the algorithm runs in
time polynomial in $m$ and $1/\eps$ and returns an estimate $\widehat b$
such that
\[
 \Pb\bigl[|\widehat b-b(M)|\le\eps\,b(M)\bigr]\ge\tfrac34 .
\]
\end{theorem}

An \emph{acyclic orientation} of an undirected graph $G$ assigns a
direction to each edge so that the resulting directed graph has no
directed cycle. Write $A(G)$ for the number of such orientations.
Computing $A(G)$ exactly is $\#\mathrm{P}$-complete~\cite{Linial86}.
The existence of an FPRAS for counting acyclic orientations was
a long-standing open problem~\cite{AFW95,OxleyWelsh02}.

\begin{corollary}\label{cor:ao}
There is a fully polynomial randomized approximation scheme for the
problem of counting the acyclic orientations of an undirected graph.
More precisely, given a graph $G=(V,E)$ and $0<\eps\le1$, the algorithm
runs in time polynomial in $|V|+|E|$ and $1/\eps$ and returns an
estimate $\widehat A$ such that
\[
 \Pb\bigl[|\widehat A-A(G)|\le\eps\,A(G)\bigr]\ge\tfrac34 .
\]
\end{corollary}

The corollary allows loops, parallel edges and isolated vertices. To
obtain it, form the \emph{cone} $\hG=\cone(G)$ by adjoining a new
vertex adjacent to every vertex of $G$. In Section~\ref{sec:graph}
we show that $A(G)$ equals the number of NBC bases of the cycle
matroid of $\hG$.

\subsection{Sampling flags to count NBC bases}\label{ss:walk}
Guo and Mousa~\cite{GM} obtain an FPRAS for $b(M)$ using the
\emph{down-up walk on NBC bases}, whose stationary distribution is
uniform. Our algorithm uses the \emph{weighted down-up walk on complete
flags of flats} proposed by Leake, Lindberg and Oveis
Gharan~\cite[Section~1.4, Question~1]{LLO25}. We call it the \emph{flag walk}.

Recall that the \emph{rank} $\rk(S)$ of a set $S\subseteq E$ is the
maximum size of an independent subset of $S$. The rank of $M$ is
$r=\rk(E)$. The \emph{closure} of $S$ is
\[
 \cl(S)=\{e\in E:\rk(S\cup\{e\})=\rk(S)\}.
\]
A \emph{flat} is a set equal to its closure. Suppose $M$ is
loopless, meaning that every singleton is independent. A
\emph{complete flag} of $M$ is a chain of flats
\[
 x=(\varnothing=F_0\subsetneq F_1\subsetneq\cdots\subsetneq F_r=E)
 \qquad\text{with}\qquad \rk(F_i)=i .
\]
Assign to each flag $x$ the weight
\begin{equation}\label{eq:layers}
 w(x)=\prod_{i=1}^r\frac{|F_i|-|F_{i-1}|}{|F_i|},
\end{equation}
and let $\pi$ be the probability distribution proportional to $w$.

For $r\ge2$, each step of the flag walk chooses $i$ uniformly from
$\{1,\ldots,r-1\}$ and resamples $F_i$ from $\pi$ conditional on the
other flats. Thus $\pi$ is stationary for the flag walk.
Write $P$ for its transition matrix and
$\operatorname{gap}(P)$ for its spectral gap, defined as one minus
the second largest eigenvalue of $P$, counting multiplicities.

\begin{theorem}\label{thm:walk}
For every loopless matroid of rank $r\ge2$ on $m$ elements, the
weighted down-up walk on complete flags of flats defined by~\eqref{eq:layers} satisfies
\[
 \operatorname{gap}(P)\ge\frac{1}{16(r-1)m^3}.
\]
\end{theorem}

The connection with counting is the identity $\sum_x w(x)=b(M)$
observed by Leake, Lindberg and Oveis Gharan~\cite{LLO25}.
To prove this identity, we fix an element $e$
and express $b(M)$ as a sum over the flats $H$ of rank $r-1$ that
omit $e$. Each $H$ contributes the number of NBC bases of the
restriction of $M$ to $H$. Averaging over $e$ gives the factor
$(m-|H|)/m$, exactly the last factor in the weight of a flag with
$F_{r-1}=H$. The identity follows by induction on the rank.

We delete elements one at a time without lowering the rank until
only a basis remains. The final matroid has one NBC basis, so the
ratios of successive counts multiply to $1/b(M)$. If $e$ is the
first element deleted, we express $b(M\setminus e)/b(M)$ as one minus the
expectation under $\pi$ of a statistic that vanishes unless
$F_1=\{e\}$ and otherwise depends only on the sizes of the flats.
The statistic lies in $[0,r]$ and the ratio is at least $1/r$.
These bounds allow us to estimate each ratio to the required
relative accuracy with polynomially many samples.

Theorem~\ref{thm:walk} and a lower bound on $\pi(x)$ ensure that,
from any starting flag, polynomially many steps suffice to sample
from $\pi$ to the required accuracy. To prove the theorem, we use
the integrated Bochner approach to down-up walks~\cite[Lemma~1.3 and
Section~3]{CL26gap}.
We expand the squared norm of a sum of operators, one for each
intermediate flat. Only consecutive levels can contribute negative
mixed terms. To bound these terms, we fix all other levels and use
the fact that any two distinct choices for the lower flat lie in
exactly one common flat at the upper level.

\subsection{Can the mixing time be bounded in terms of rank alone?}
For $0<\delta<1$, let $t_{\rm mix}(\delta)$ be the least number of
steps after which the law of the flag walk from every starting flag is
within total variation distance $\delta$ of $\pi$. For distributions
$\nu$ and $\pi$ on flags, this distance is
$\norm{\nu-\pi}_{\TV}=\tfrac12\sum_x|\nu(x)-\pi(x)|$.

Leake, Lindberg and Oveis Gharan~\cite[Section~1.4, Question~1]{LLO25}
asked whether their methods could show that this walk mixes in time
polynomial in the number $d=r-1$ of intermediate flats. In particular,
is there a polynomial $p$ such that $t_{\rm mix}(1/4)\le p(d)$ for
every loopless matroid, independently of $m$?

We answer this question in the negative. The mixing time is unbounded
even when $d=3$ and the matroid is simple, meaning that every set of
at most two elements is independent.

\begin{theorem}\label{thm:lower}
For every prime $q$ there is a simple matroid of rank four on $m=q^2+2$
elements for which the weighted down-up walk on complete flags of flats satisfies
\[
 t_{\rm mix}(1/4)>\frac{q}{2}=\frac{\sqrt{m-2}}2,
 \qquad \operatorname{gap}(P)<\frac1q .
\]
\end{theorem}

To prove Theorem~\ref{thm:lower}, we add two elements to an affine
plane of prime order $q$ and truncate to rank four. We exhibit a set
$S$ of flags with $0<\pi(S)\le 1/2$. If the initial flag is drawn
from $\pi$ conditioned on $S$, the probability of leaving $S$ in
one step is less than $1/(2q)$. A union bound along a stationary
trajectory then shows that some starting flag requires more than
$q/2$ steps to mix. Thus no function of the rank alone bounds the
mixing time.
The dependence on $m$ in Theorem~\ref{thm:walk} is compatible with
an FPRAS because the input enumerates all $m$ elements.

\medskip\noindent\textbf{Organization of the paper.}
Section~\ref{sec:flags} shows that the total weight of the flags
is $b(M)$. Section~\ref{sec:reduction} reduces counting NBC bases to
estimating deletion ratios. Section~\ref{sec:gap} proves
Theorem~\ref{thm:walk}. Section~\ref{sec:sampler} implements the
sampler using fair bits and completes the proof of
Theorem~\ref{thm:fpras}. Section~\ref{sec:graph} derives
Corollary~\ref{cor:ao}, and Section~\ref{sec:lower} proves
Theorem~\ref{thm:lower}. Appendix~\ref{sec:lean} describes the Lean
certificate, which verifies the approximation guarantees, the graph
reduction and both bounds for the flag walk. The running-time
analysis appears only in Sections~\ref{ss:time} and~\ref{sec:graph}.

\section{Counting by weighted flags}\label{sec:flags}

Throughout, $M$ is a matroid on $E$, with $m=|E|$ and $r=\rk(E)$.
We write $\rk_M(S)$ and $\cl_M(S)$ when the matroid is not clear
from the context. The rank function is monotone, $\rk(\varnothing)=0$,
and adjoining one element increases rank by at most one. If an element
is spanned by $S$, that is, belongs to $\cl(S)$, it is spanned by every
superset of $S$. These are the rank axioms we use. In particular,
adding the elements of $\cl(S)$ one at a time shows that
$\rk(\cl(S))=\rk(S)$. It follows that $\cl(S)$ is the least flat
containing $S$. Strictly nested flats have distinct ranks.

A set $S$ is independent if $\rk(S)=|S|$ and spanning if $\rk(S)=r$.
A basis is an independent spanning set. An element $e$ is a loop if
$\rk(\{e\})=0$. A loop is a circuit of size one, so in its presence
the empty set is a broken circuit and $b(M)=0$.

\subsection{A signed sum}
For $e\in E$ put $S_{>e}=\{x\in S:x>e\}$. Call $e$ a witness for
$S$ if $e\in\cl(S_{>e})$. This condition holds exactly when $S$
contains a broken circuit obtained by removing $e$. Indeed, if $e$
is a witness, choose an inclusion-minimal $I\subseteq S_{>e}$
spanning $e$. Then $I$ is independent, since otherwise a basis of
$I$ would be a smaller set spanning $e$. Adding $e$ to $I$ gives a
dependent set. Removing any member restores independence by the
minimality of $I$. Conversely, every element of a circuit is spanned
by the other elements.

\begin{lemma}\label{lem:signed}
For every ordered matroid $M$,
\begin{equation}\label{eq:signed}
 b(M)=(-1)^r\sum_{\substack{S\subseteq E\\ \rk(S)=r}}(-1)^{|S|}.
\end{equation}
\end{lemma}
\begin{proof}
For every spanning set with a witness, toggle membership of its
largest witness $e$. The rank does not change, since $S_{>e}$ spans
$e$. The tests for $e$ and for all larger elements are unchanged,
so this operation is a sign-reversing involution. Every dependent
set contains a circuit and hence a broken circuit. The remaining
spanning sets are precisely the NBC bases, each contributing one.
\end{proof}

The characteristic polynomial of $M$ is
\[
 \chi_M(t)=\sum_{S\subseteq E}(-1)^{|S|}t^{r-\rk(S)}.
\]
Thus Lemma~\ref{lem:signed} gives $b(M)=(-1)^r\chi_M(0)$, the
constant-term case of the Whitney--Rota broken circuit
theorem~\cite[pp.~358--359]{Rota64}. In particular, $b(M)$ is
independent of the order.

\subsection{The last proper flat}\label{ss:weights}
Suppose $M$ is loopless. Write $\Fl(M)$ for the set of complete
flags of $M$. For a flag $x=(F_0,\ldots,F_r)$, put $A_i(x)=|F_i|$
for $0\le i\le r$ and $\Delta_i(x)=A_i(x)-A_{i-1}(x)$ for
$1\le i\le r$. We omit $x$ when it is clear from the context.
With the convention that an empty product is one, we can write
the weight in~\eqref{eq:layers}, its total and the flag law as
\[
 w(x)=\prod_{i=1}^r\frac{\Delta_i}{A_i},\qquad
 \cZ(M)=\sum_{x\in\Fl(M)}w(x),\qquad
 \pi(x)=\frac{w(x)}{\cZ(M)} .
\]

If $L\subsetneq U$ are flats and
$e\in U\setminus L$, then $\cl(L\cup\{e\})$ is a flat of rank
$\rk(L)+1$ contained in $U$. If $\rk(U)=\rk(L)+1$, this flat must be
$U$. Thus any missing ranks between nested flats can be filled in.
In particular, a complete flag exists.

A \emph{hyperplane} is a flat of rank $r-1$. For a flat $H$, write
$M|H$ for the restriction of $M$ to $H$. The
flats of $M|H$ are precisely the flats of $M$ contained in $H$,
since $\cl(S)\subseteq H$ whenever $S\subseteq H$.

The following recurrence is the atom case of Weisner's identity
for the lattice of flats, as used in the proof of Theorem~4
in~\cite{Rota64}. We give a direct proof.

\begin{lemma}\label{lem:rec}
For $e\in E$,
\[
 b(M)=\sum_{\substack{H\text{ hyperplane}\\ e\notin H}} b(M|H).
\]
\end{lemma}
\begin{proof}
The sum of $(-1)^{|S|}$ over sets $S$ for which $S\cup\{e\}$ spans
is zero, by toggling $e$. The spanning sets in the sum contribute
$(-1)^r b(M)$ by Lemma~\ref{lem:signed}. Every other set in the
sum has rank $r-1$ and its closure is a hyperplane missing $e$.
Conversely, if $H$ is a hyperplane missing $e$ and $S$ spans $M|H$,
then $\cl(S)=H$ and adjoining $e$ raises the rank to $r$. Thus the
sets with closure $H$ are exactly the spanning sets of $M|H$.
Their contribution is $(-1)^{r-1}b(M|H)$. Adding gives the identity.
\end{proof}

Leake, Lindberg and Oveis Gharan~\cite[Section~1.4, Question~1]{LLO25}
observed that the total flag weight is $b(M)$. We use the same
averaging argument as in the proof of their Corollary~6.7.

\begin{proposition}\label{prop:total}
For every loopless matroid $M$, $\cZ(M)=b(M)>0$.
\end{proposition}
\begin{proof}
If $r=0$, the ground set is empty. There is one flag of weight one
and one NBC basis. Otherwise, averaging Lemma~\ref{lem:rec} over $e$
gives
\[
 b(M)=\sum_{H\text{ hyperplane}}\frac{m-|H|}{m}\,b(M|H).
\]
Grouping flags by $F_{r-1}=H$ gives the same recurrence for $\cZ(M)$.
Indeed, removing $F_r$ leaves a complete flag of $M|H$ and removes
just the factor $(m-|H|)/m$ from its weight. Induction proves equality.
Positivity follows from the existence of a flag and its positive weight.
\end{proof}

\section{Estimating deletion ratios}\label{sec:reduction}

Deletion $M\setminus e$ restricts the rank function to
$E\setminus\{e\}$. Contraction $M/e$ has rank function
$\rk_{M/e}(S)=\rk_M(S\cup\{e\})-\rk_M(\{e\})$ on the same ground set
as the deletion. An element is a \emph{coloop} if deleting it lowers
the rank.

If $e$ is a coloop, every basis contains $e$ and no circuit does.
Removing $e$ therefore gives a bijection of NBC bases with those
of $M\setminus e$. In this case $M/e=M\setminus e$. If $e$ is
neither a loop nor a coloop, splitting~\eqref{eq:signed} according
to membership of $e$ gives
\begin{equation}\label{eq:dc}
 b(M)=b(M\setminus e)+b(M/e).
\end{equation}
For the sets containing $e$, contraction decreases the size and
rank by one, preserving the sign. The identity also applies when
the contraction has a loop.

\subsection{A lower bound on the ratio}
For loopless matroids of rank at least two, the following bound was
also proved by Guo and Mousa~\cite[Lemma~3.6]{GM}. We give a
different proof by induction using deletion and contraction.

\begin{lemma}\label{lem:ratio}
If $e$ is not a coloop, then $b(M)\le r\,b(M\setminus e)$.
\end{lemma}
\begin{proof}
We induct on $m$. If $M$ has a loop, the left side is zero. We may
therefore suppose that $M$ is loopless. Put $N=M\setminus e$, of rank
$r$. Its ground set is nonempty, since otherwise $e$ would be a loop.
Choose any element $f$ of $N$. Contraction of $f$ commutes with
deletion of $e$ by the rank formula. Both $M/f$ and $N/f$ have rank
$r-1$, so induction gives
\[
 b(M/f)\le(r-1)b(N/f).
\]

If $f$ is not a coloop of $N$, then $N\setminus f$ has rank $r$,
as does $M\setminus f$. Induction gives
$b(M\setminus f)\le r\,b(N\setminus f)$. Adding the two inequalities
and applying~\eqref{eq:dc} to $f$ proves the claim.

Suppose $f$ is a coloop of $N$. Then
$b(N/f)=b(N\setminus f)=b(N)$. If $f$ is also a coloop of $M$,
then $b(M)=b(M/f)$ and the contraction bound suffices. Otherwise
$M\setminus f$ has rank $r$, whereas $N\setminus f$ has rank $r-1$.
Thus $e$ is a coloop of $M\setminus f$, and
\[
 b(M)=b(M\setminus f)+b(M/f)
 \le b(N\setminus f)+(r-1)b(N/f)=r\,b(N).
\]
\end{proof}

\subsection{A statistic of the first flat}
Let $M$ be loopless and let $e$ be a noncoloop. Write $\one_B$ for
the indicator of an event $B$. For a complete flag $x$ define
\begin{equation}\label{eq:stat}
 X_e(x)=\one_{\{F_1=\{e\}\}}\prod_{i=2}^r\frac{A_i}{A_i-1}.
\end{equation}

\begin{lemma}\label{lem:stat}
For every flag $x$, $0\le X_e(x)\le r$, and
\[
 \rho_e=\frac{b(M\setminus e)}{b(M)}=1-\Ex_\pi X_e
 \qquad\text{with}\qquad \frac1r\le\rho_e\le1.
\]
\end{lemma}
\begin{proof}
Since $A_i\ge i$, the product is at most
$\prod_{i=2}^r i/(i-1)=r$. If $\cl(\{e\})\ne\{e\}$, then $\{e\}$
is not a flat and $M/e$ has a loop. Thus $X_e$ vanishes and
$b(M/e)=0$.

Otherwise $M/e$ is loopless. By the contraction rank formula, removing
$e$ gives a bijection from flats containing $e$ to flats of $M/e$,
lowering ranks by one. Consequently the flags with $F_1=\{e\}$
correspond bijectively to complete flags of $M/e$. In passing to the
contracted flag we drop the first factor of~\eqref{eq:layers}, which
is one. Each remaining numerator stays fixed and each denominator
decreases by one. The new weight is $w(x)X_e(x)$. By
Proposition~\ref{prop:total} applied to $M/e$, these weights sum
to $b(M/e)$.

Thus in both cases $\sum_{x\in\Fl(M)} w(x)X_e(x)=b(M/e)$.
Dividing by $\cZ(M)=b(M)>0$ (Proposition~\ref{prop:total}) gives
$\Ex_\pi X_e=b(M/e)/b(M)$. Now apply~\eqref{eq:dc} and
Lemma~\ref{lem:ratio}.
\end{proof}

\subsection{The estimator}\label{ss:estimate}
Test the singletons and return zero if there is a loop. A loopless
matroid of rank at most one has one NBC basis. In rank one the basis
consists of the least element. If $m=r$, the ground set is independent
and we also return one.

In all remaining cases put $p=m-r\ge1$. Starting with $M_0=M$, let
$e_j$ be the first element in the input enumeration whose deletion
from $M_j$ preserves rank, and let $M_{j+1}=M_j\setminus e_j$, for
$0\le j<p$. Such an element exists since any element outside a basis
can be deleted. The matroids $M_j$ are loopless restrictions of rank
$r$, and $M_p$ has just one basis. Write $\pi_j$ for the flag law of
$M_j$. By Lemma~\ref{lem:stat},
\[
 \rho_j=1-\Ex_{\pi_j}X_{e_j}=\frac{b(M_{j+1})}{b(M_j)},\qquad
 \prod_{j=0}^{p-1}\rho_j=\frac{1}{b(M)}.
\]

Guo and Mousa~\cite[Equation~(3.25)]{GM} use the same telescoping
product. They place $e_j$ last in the order on the ground set of
$M_j$ and use the down-up walk on NBC bases to estimate the probability
that a uniformly random NBC basis omits $e_j$. We use the weighted down-up walk on
complete flags of flats to estimate $\Ex_{\pi_j}X_{e_j}$.

For the requested relative error $0<\eps\le1$, put
$a=\lceil 1/\eps\rceil$ and set
\begin{equation}\label{eq:params}
 \xi=\frac1{8pra},\qquad L=16pr^2a,\qquad N=16pr^2(8pra)^2 .
\end{equation}
At stage $j$ take $N$ independent samples from a law within total
variation distance $1/L$ of $\pi_j$. Section~\ref{sec:sampler}
constructs these samples. Let $\overline X_j$ be the sample mean
of $X_{e_j}$. Compute
\begin{equation}\label{eq:est}
 \widehat\rho_j=\max\{1/r,1-\overline X_j\},\qquad
 \widehat b=\left(\prod_{j=0}^{p-1}\widehat\rho_j\right)^{-1}.
\end{equation}

\begin{lemma}\label{lem:accuracy}
With probability at least $3/4$, $|\widehat b-b(M)|\le\eps\,b(M)$.
\end{lemma}
\begin{proof}
Since $0\le X_{e_j}\le r$, the bias of the sample mean is at most
$r/L=\xi/2$ and its variance is at most $r^2/N$. By Chebyshev's
inequality and a union bound, the probability that any sample mean
differs from its own expectation by more than $\xi/2$ is at most
$4pr^2/(N\xi^2)=1/4$. On the complementary event,
$|\widehat\rho_j-\rho_j|\le\xi$ for every $j$, since clipping at the
lower bound cannot increase the error.

Both ratios are at least $1/r$, so their quotient in either direction
is at least $1-r\xi$. Multiplying and using Bernoulli's inequality gives
\[
 \min\left\{\frac{\widehat b}{b(M)},\frac{b(M)}{\widehat b}\right\}
 \ge (1-r\xi)^p\ge 1-pr\xi\ge1-\frac{1}{4a}.
\]
The claim follows from $1/a\le\eps$ and
$(1-1/(4a))(1+1/a)\ge1$ for $a\ge1$.
\end{proof}

\section{A discrete spectral gap bound}\label{sec:gap}

Let $M$ be a loopless matroid of rank $r\ge2$, and put $k=r-1$.
In this section $m$ may be any upper bound on the size of its
ground set. This lets us use the same $m$ throughout the deletion
sequence. We use the notation of Section~\ref{ss:weights}.

\subsection{The weighted down-up walk on complete flags of flats}\label{ss:heat}
We view the transition matrix $P$ from Section~\ref{ss:walk} as an operator on functions
by $(Pf)(x)=\sum_y P(x,y)f(y)$.
For $1\le i\le k$, let $[x]_i$ be the fibre of all flags agreeing with $x$
outside level $i$. Each step is a heat-bath update. It chooses $i$
uniformly and draws a flag in
$[x]_i$ according to $\pi$ conditioned on this fibre. Writing
$\pi(B)=\sum_{y\in B}\pi(y)$ for a set of flags $B$, we have
\[
 P=\frac1k\sum_{i=1}^k P_i,\qquad
 (P_i f)(x)=\frac{\sum_{y\in[x]_i}\pi(y)f(y)}{\pi([x]_i)}.
\]
Only factors $i$ and $i+1$ of the weight can change in this update, and
$A_{i+1}$ is fixed. Thus the conditional probability of a candidate $F$
for $F_i$ is proportional to
\begin{equation}\label{eq:gap-site}
 \frac{(\abs F-A_{i-1})(A_{i+1}-\abs F)}{\abs F}.
\end{equation}
For a probability law $\nu$ on flags, write
$\ip{f}{g}_\nu=\Ex_\nu[fg]$ and $\norm f_\nu^2=\ip{f}{f}_\nu$.
Since $f-P_i f$ has $\pi$-mean zero on each fibre, $P_i$ is the orthogonal
projection in $L^2(\pi)$ onto the functions constant on those fibres.
Thus $P$ is reversible with stationary law $\pi$ and is positive
semidefinite. Writing $I$ for the identity operator, we have
\begin{equation}\label{eq:gap-heat}
 \ip{f}{(I-P)f}_\pi=\frac1k\sum_{i=1}^k\Ex_\pi[(f-P_i f)^2].
\end{equation}

Since $P$ is self-adjoint and fixes constants, its second largest
eigenvalue is the maximum of
$\ip{f}{Pf}_\pi$ over mean-zero functions of unit norm. Thus
Theorem~\ref{thm:walk} is equivalent to the Poincar\'e inequality
\begin{equation}\label{eq:gap-bound}
 \Var_\pi(f)\le 16 k m^3\,\ip{f}{(I-P)f}_\pi
 \qquad (f\colon\Fl(M)\to\R).
\end{equation}

Indeed, subtracting $\Ex_\pi f$ preserves the right side
by~\eqref{eq:gap-heat}, and the variance is the squared norm of the
centered function.

We introduce an auxiliary probability measure $\mu$ and an operator
$D=\sum_i D_i$. Each $D_i$ uses a uniform average over a fibre.
Only consecutive levels can contribute negative mixed terms to
$\norm{Df}_\mu^2$. We control these terms on intervals of rank three.

\subsection{Uniform averages and the auxiliary measure}
Set $\eta=1/(4m^2)$ and $q(t)=t-\eta t^2$. Define
\[
 \widetilde w(x)=\prod_{i=1}^r\frac{\Delta_i}{q(A_i)},\qquad
 \mu(x)=\frac{\widetilde w(x)}{\sum_{y\in\Fl(M)}\widetilde w(y)},\qquad
 c_i(x)=\frac{q(A_i)}{\Delta_i\Delta_{i+1}}\quad(1\le i\le k).
\]
We have $0<c_i\le m$ since $0<q(t)\le t$ for $0<t\le m$ and all
increments are positive integers. Also,
\[
 1\ge\frac{w(x)}{\widetilde w(x)}
   =\prod_{i=1}^r(1-\eta A_i)
   \ge 1-\eta\sum_{i=1}^r A_i
   \ge 1-\eta rm\ge\frac34 .
\]
Here the product inequality follows by induction since $0\le\eta A_i\le1$.
Summing the weight bounds and normalizing gives both
\begin{equation}\label{eq:gap-laws}
 \pi(x)\le 2\mu(x)\qquad\text{and}\qquad\mu(x)\le 2\pi(x).
\end{equation}

Let $(U_i f)(x)$ be the uniform average of $f$ on $[x]_i$, and put
\[
 D_i f=c_i(f-U_i f),\qquad D=\sum_{i=1}^k D_i .
\]
The product $\mu(x)c_i(x)$ is constant on $[x]_i$. Indeed, the two
factors of $\widetilde w$ involving $F_i$, when multiplied by $c_i$,
give $1/q(A_{i+1})$. Consequently $f-U_i f$ is orthogonal to every
function constant on these fibres for the weights $\mu c_i$. It follows that
\[
 \ip{g}{D_i f}_\mu=\Ex_\mu[c_i(g-U_i g)(f-U_i f)] .
\]
Thus $D$ is self-adjoint and positive semidefinite in $L^2(\mu)$, with
\begin{equation}\label{eq:gap-energy}
 \ip{f}{Df}_\mu=\sum_{i=1}^k\Ex_\mu[c_i(f-U_i f)^2].
\end{equation}

The connectivity of flags follows from Herscovici's theorem on
maximal chains in semimodular lattices~\cite[Theorem~3.6]{Her98}.
We give a direct proof.

\begin{lemma}\label{lem:gap-connected}
A function constant on each single-site fibre is constant on all
flags. In particular, $\ker D$ consists of the constant functions.
\end{lemma}
\begin{proof}
Suppose the current flag agrees with a target flag $x'$ through rank $\ell<r$.
Choose $e\in F'_{\ell+1}\setminus F_\ell$, so that
$\cl(F_\ell\cup\{e\})=F'_{\ell+1}$. Let $h$ be the first rank containing $e$
in the current flag. If $h>\ell+1$, replace $F_{h-1}$ by
$\cl(F_{h-2}\cup\{e\})$. This flat lies between $F_{h-2}$ and $F_h$ and
has rank $h-1$. The change preserves the agreed prefix and decreases $h$
by one. Repetition brings $e$ to rank $\ell+1$, where the flat containing
$F_\ell\cup\{e\}$ must be $F'_{\ell+1}$. Induction on the length of the
prefix completes the construction. A function constant on each
fibre has the same value before and after every change. By \eqref{eq:gap-energy}, a function in $\ker D$ is constant
on each fibre, and hence on all flags. Conversely $D$ annihilates constants.
\end{proof}

\subsection{Splitting the diagonal terms}
At site $i$ put $p=A_{i-1}$, $a=\Delta_i$ and $d=\Delta_{i+1}$. Define
two nonnegative functions on flags by
\[
 \beta_i=\frac{a\,q(p+a+d)}{(a+d)q(p+a)},\qquad
 \gamma_i=\frac{d\,q(p)}{(a+d)q(p+a)} .
\]
The linear interpolation of $q$ at $p+a$ from the endpoints $p$ and
$p+a+d$ falls short of $q(p+a)$ by exactly $\eta ad$. Indeed,
\[
 q(p+a)-\frac{a\,q(p+a+d)+d\,q(p)}{a+d}=\eta ad .
\]
Multiplication by $1/(ad)$ gives
\begin{equation}\label{eq:gap-surplus}
 (1-\beta_i-\gamma_i)c_i=\eta .
\end{equation}
We assign the fractions $\beta_i$ and $\gamma_i$ of $(D_i f)^2$ to the
pairs with the right and left neighbours, respectively.

For $j\ge i+2$ we have
\begin{equation}\label{eq:gap-far}
 \ip{D_i f}{D_j f}_\mu\ge 0 .
\end{equation}
To see this, fix all levels except $i,j$. The admissible choices form a
Cartesian product, since the two neighbours of each variable flat are fixed.
The weight $\mu c_i c_j$ is constant on this product. In fact $\mu c_i$
is constant when only $F_i$ varies and $c_j$ is then unchanged, and the
same argument applies with $i,j$ interchanged. In the uniform inner product
on the product, $U_i$ and $U_j$ are commuting orthogonal projections.
Writing this inner product with a subscript $0$, we get
\[
 \ip{(I-U_i)f}{(I-U_j)f}_0
   =\norm{(I-U_i)(I-U_j)f}_0^2\ge0 .
\]
Summing over the fixed levels with the corresponding positive factors proves
\eqref{eq:gap-far}.

\subsection{Two consecutive levels}
\begin{lemma}\label{lem:gap-adjacent}
For $1\le i<k$ and every $f\colon\Fl(M)\to\R$,
\begin{equation}\label{eq:gap-adjacent}
 \Ex_\mu\!\left[\beta_i(D_i f)^2+\gamma_{i+1}(D_{i+1}f)^2
                     +2(D_i f)(D_{i+1}f)\right]\ge 0 .
\end{equation}
\end{lemma}
\begin{proof}
Fix every level except $i$ and $i+1$. The interval between
$L=F_{i-1}$ and $U=F_{i+2}$ has rank three. Call its flats of rank
$\rk(L)+1$ \emph{points} $X$ and those of rank $\rk(L)+2$ \emph{lines} $Y$.
A completion of the flag is exactly an incidence $X\subset Y$. Every
point and every line occurs, since the missing ranks can be filled in.

For every $e\in U\setminus L$ the unique point containing $e$ is
$\cl(L\cup\{e\})$. Thus the sets $X\setminus L$ partition
$U\setminus L$, and those with $X\subset Y$ partition
$Y\setminus L$ for each line $Y$.

Two distinct points $X,X'$ lie on exactly one line. Choose
$e\in X'\setminus L$. By the partition, $e\notin X$. Therefore
$\cl(X\cup\{e\})$ is a line contained in $U$. It contains $X$ and
also $X'=\cl(L\cup\{e\})$. Any line containing both points contains
this closure and hence equals it by equality of ranks.

Put $p=\abs L$, $c=\abs{U\setminus L}$, $a_X=\abs{X\setminus L}$ and
$b_Y=\abs{Y\setminus L}$. The partitions give
\begin{equation}\label{eq:gap-sizes}
 c=\sum_X a_X,\qquad b_Y=\sum_{X\subset Y}a_X .
\end{equation}
Write $f_{XY}$ for the value of $f$ at the completion $(X,Y)$.
Let $s_X$ be its uniform average over lines through $X$, and $t_Y$ its
uniform average over points on $Y$. At the completion $x$ corresponding to $(X,Y)$ we have
$(U_i f)(x)=t_Y$ and $(U_{i+1}f)(x)=s_X$.

For an incidence abbreviate $a=a_X$, $b=b_Y$, $u=f_{XY}$, $s=s_X$,
$t=t_Y$. We have $0<a<b<c$. The three varying increments are
$a,b-a,c-b$, and the mass of the completion is
\[
 \mu(X,Y)=K\,\frac{a(b-a)(c-b)}{q(p+a)q(p+b)},
\]
where $K>0$ is independent of the incidence and includes the fixed factor
$1/q(p+c)$. The rates are $c_i=q(p+a)/(a(b-a))$ and
$c_{i+1}=q(p+b)/((b-a)(c-b))$. Consequently,
\[
 \mu(X,Y)c_i c_{i+1}=\frac{K}{b-a},\qquad
 \beta_i\frac{c_i}{c_{i+1}}=\frac{c-b}{b},\qquad
 \gamma_{i+1}\frac{c_{i+1}}{c_i}=\frac{a}{c-a}.
\]
The contribution of this interval to \eqref{eq:gap-adjacent} is therefore
$K\sum_{X\subset Y} Q_{XY}$, summed over all incidences, where
\[
 Q_{XY}=\frac{c-b}{b(b-a)}(u-t)^2
        +\frac{a}{(c-a)(b-a)}(u-s)^2+\frac{2}{b-a}(u-t)(u-s).
\]
We may subtract a common constant from all $f_{XY}$ in this interval.
Both means shift by the same constant, so every $Q_{XY}$ is unchanged.
Subtracting the average of the $s_X$ over the points, we arrange that
$\sum_X s_X=0$.

Completing the square in $u$ gives the identity
\begin{equation}\label{eq:gap-square}
\begin{aligned}
 Q_{XY}={}&
 \frac{c+b-a}{cb(c-a)(b-a)}\bigl(cu-(c-a)t-bs\bigr)^2\\
 &+\frac{2t}{b}(u-t)+\frac{2s}{c-a}(u-s)\\
 &+\frac1c\left(\frac{c-b}{c-a}s^2+\frac ab t^2-2ts\right).
\end{aligned}
\end{equation}
The first line is nonnegative. In the second line the first term sums to
zero for each fixed $Y$, and the second sums to zero for each fixed $X$.

To sum the last line of~\eqref{eq:gap-square}, we use the incidence
identity in the proof of Theorem~3.7 of Br\"and\'en and Leake~\cite{BL21}.
For a matrix formulation, see~\cite[Section~9.4]{LLO25}.
We give the calculation in our notation.

Let $d_X$ be the number of lines through $X$ and
$S_Y=\sum_{X\subset Y}s_X$. Each other point occurs on exactly one
line through $X$. By \eqref{eq:gap-sizes},
$\sum_{Y\supset X}(b_Y-a_X)=c-a_X$, whence
\[
 \sum_{Y\supset X}(c-b_Y)=(d_X-1)(c-a_X).
\]
Also, in $\sum_Y S_Y^2$, the square of $s_X$ occurs $d_X$ times and each
ordered product of two distinct point values occurs once. Hence
\[
 \sum_Y S_Y^2
   =\sum_X(d_X-1)s_X^2+\left(\sum_Xs_X\right)^2
   =\sum_X(d_X-1)s_X^2 .
\]
Since $\sum_{X\subset Y}a_X/b_Y=1$ for each $Y$, the last line of
\eqref{eq:gap-square} sums over all incidences to
\[
 \frac1c\left(\sum_X(d_X-1)s_X^2+\sum_Y t_Y^2-2\sum_Y t_Y S_Y\right)
   =\frac1c\sum_Y(t_Y-S_Y)^2 .
\]
This proves nonnegativity on each interval. Summing over all choices of
the fixed levels proves the lemma.
\end{proof}

\subsection{From the auxiliary operator to the flag walk}
\begin{proof}[Proof of Theorem~\ref{thm:walk}]
Expand $\norm{Df}_\mu^2$ as a sum of diagonal terms and twice the mixed
inner products. Discard the nonnegative terms \eqref{eq:gap-far}.
For each consecutive pair, Lemma~\ref{lem:gap-adjacent} bounds the mixed
term together with the two assigned fractions of the diagonal terms.
The unused fractions at the ends, $\gamma_1$ and $\beta_k$, are
nonnegative. This also covers $k=1$, when there are no pairs. We obtain
\begin{equation}\label{eq:gap-operator}
\begin{aligned}
 \norm{Df}_\mu^2
 &\ge \sum_{i=1}^k\Ex_\mu[(1-\beta_i-\gamma_i)(D_i f)^2]\\
 &=\eta\sum_{i=1}^k\Ex_\mu[c_i(f-U_i f)^2]
  =\eta\,\ip{f}{Df}_\mu ,
\end{aligned}
\end{equation}
using \eqref{eq:gap-surplus} and \eqref{eq:gap-energy}.

We first deduce $\eta\Var_\mu(f)\le\ip{f}{Df}_\mu$. Let $h=f-\Ex_\mu f$.
By self-adjointness and Lemma~\ref{lem:gap-connected}, $D$ maps the
mean-zero subspace into itself and is injective there. This subspace is
finite dimensional, so $h=Dg$ for some $g$. Positivity of $D$ gives
\[
\begin{aligned}
 0&\le\ip{h-\eta g}{D(h-\eta g)}_\mu\\
  &=\ip{h}{Dh}_\mu-2\eta\norm h_\mu^2+\eta^2\ip{g}{Dg}_\mu\\
  &\le\ip{h}{Dh}_\mu-\eta\norm h_\mu^2,
\end{aligned}
\]
where the last step is \eqref{eq:gap-operator} applied to $g$. This proves
the claim since $D$ annihilates constants.

Finally, evaluating the minimum $\Var_\pi(f)=\min_{z\in\R}\Ex_\pi[(f-z)^2]$
at $z=\Ex_\mu f$ and using \eqref{eq:gap-laws} gives
$\Var_\pi(f)\le2\Var_\mu(f)$. On each $i$-fibre the uniform average $U_i f$
minimizes the squared error with weights $\mu c_i$, so $P_i f$ is an
admissible competitor. Thus
\[
\begin{aligned}
 \Var_\pi(f)
 &\le\frac{2}{\eta}\sum_{i=1}^k\Ex_\mu[c_i(f-U_i f)^2]
 \le\frac{2}{\eta}\sum_{i=1}^k\Ex_\mu[c_i(f-P_i f)^2]\\
 &\le\frac{4m}{\eta}\sum_{i=1}^k\Ex_\pi[(f-P_i f)^2]
 =\frac{4mk}{\eta}\,\ip{f}{(I-P)f}_\pi .
\end{aligned}
\]
The last line uses $c_i\le m$, \eqref{eq:gap-laws} and
\eqref{eq:gap-heat}. Substituting $\eta=1/(4m^2)$ yields
\eqref{eq:gap-bound}.
\end{proof}

\section{Sampling with fair bits}\label{sec:sampler}

We implement the sampler of Section~\ref{ss:estimate} by rounding
the transition probabilities of the weighted down-up walk on complete
flags of flats. At stage $j$ let $P$ be the exact transition matrix
for $M_j$, write $\pi=\pi_j$ and put $k=r-1$. Keep $m=|E|$ fixed throughout.
With the parameters in~\eqref{eq:params}, set
\[
 B=16km^3,\qquad T=B(rm+L),\qquad b=kmTL.
\]
Here $b$ without an argument is the number of random bits per step.

\begin{proposition}\label{prop:sampler}
At every stage we can draw a flag with law within total variation
distance $1/L$ of $\pi$ using exactly $Tb$ independent fair bits.
\end{proposition}
\begin{proof}
\emph{Initial flag.}
Let $E_j$ be the ground set of $M_j$. Starting with the empty flat,
adjoin the first element of $E_j$ outside the current flat and take
the closure in $M_j$. Each step increases the rank by one, so after
$r$ steps we have a complete flag $x$.

\emph{Mixing of the exact flag walk.}
We give the standard argument relating the spectral gap to the
mixing time~\cite[Theorem~12.4]{LP17}.
Each factor of~\eqref{eq:layers} is at least $1/m$, so $w(x)\ge m^{-r}$.
There are at most $m^r$ flags, since each can be specified by a
sequence of $r$ elements to adjoin before taking closures. Each
weight is at most one. Hence $\pi(x)\ge m^{-2r}$ for every flag $x$.

For a mean-zero $f$, put $g=Pf$ and $\rho=1-1/B>0$. The function
$g$ also has mean zero. By Theorem~\ref{thm:walk},
$\ip{h}{Ph}_\pi\le \rho\norm h_\pi^2$ for $h=f,g$.
Using self-adjointness and positivity of $P$ gives
\[
\begin{aligned}
 0&\le\ip{\rho f-g}{P(\rho f-g)}_\pi\\
  &=\rho^2\ip{f}{Pf}_\pi-2\rho\norm g_\pi^2+\ip{g}{Pg}_\pi\\
  &\le\rho^3\norm f_\pi^2-\rho\norm g_\pi^2 .
\end{aligned}
\]
Thus $\norm{Pf}_\pi\le\rho\norm f_\pi$.
By reversibility, the density of the law at time $t$ relative
to $\pi$, minus one, is $P^t$ applied to
$\one_{\{x\}}/\pi(x)-1$. The latter has squared norm $1/\pi(x)-1$.
Cauchy--Schwarz therefore gives
\[
 \sum_y |P^t(x,y)-\pi(y)|
 \le m^r(1-1/B)^t\le \exp(r\log m-t/B).
\]
In particular, $t_{\rm mix}(\delta)\le
\lceil B(r\log m+\log(1/\delta))\rceil$ for $0<\delta<1$.
For $t=T$ the sum is at most $1/L$, since
$r\log m+\log L\le rm+L$.

\emph{Listing a row.}
Fix the current flag $x=(F_0,\ldots,F_r)$. Visit $i=1,\ldots,k$
in order. For each ordered pair $(e,f)$ of original labels, in
lexicographic order, compute
\[
 U=\cl(F_{i-1}\cup\{e\}),\qquad V=\cl(U\cup\{f\}).
\]
Here we discard trials with a deleted label. Equivalently, we may
extend closure to $A\subseteq E$ by $A\cup\cl_{M_j}(A\cap E_j)$.
A deleted label then persists in $V$ and fails the test $V=F_{i+1}$.

If $e\notin F_{i-1}$, $f\notin U$ and $V=F_{i+1}$, record the flag
obtained by replacing $F_i$ by $U$. Both additions raise rank by
one. Conversely, given an admissible replacement $U$, choose
$e\in U\setminus F_{i-1}$ and $f\in F_{i+1}\setminus U$. The two
closures then give $U$ and $F_{i+1}$ by equality of ranks.
For each $i$ the first label determines $U$. Thus there are at most
$m$ distinct replacements per level. Keep the last occurrence of
each distinct flag across all levels, in order. The resulting list
$y_1,\ldots,y_s$ is exactly the support of $P(x,\cdot)$ and
$s\le km$. The flag $x$ occurs once in the list, although it can
be obtained at every level.

\emph{Computing the cumulative probabilities.}
For any flag $y$, the positive integers $A_i(y)$ are distinct and at
most $m$. Hence $\prod_i A_i(y)$ divides $m!$, and
\[
 W(y)=m!\,w(y)
 =\left(\prod_{i=1}^r\Delta_i(y)\right)
   \frac{m!}{\prod_{i=1}^r A_i(y)}
\]
is an integer between $1$ and $m!$. Set $W_{ih}=W(y_h)$ if $y_h$
agrees with $x$ off site $i$, and $W_{ih}=0$ otherwise. Put
\[
 d_i=\sum_{h=1}^s W_{ih},\qquad Q=\prod_{i=1}^k d_i,\qquad
 n_h=\sum_{i=1}^k W_{ih}\frac{Q}{d_i},\qquad
 S_\ell=\sum_{h=1}^\ell n_h .
\]
Each $d_i$ is positive because $x$ is an admissible choice.
The conditional probability of $y_h$ at site $i$ is $W_{ih}/d_i$,
so $P(x,y_h)=n_h/(kQ)$ and $S_s=kQ$. Summing over the sites here
retains every contribution to the probability of staying at $x$.

\emph{Rounding a row.}
For $0\le\ell\le s$ compute by integer division
\[
 c_\ell=\left\lfloor\frac{2^b S_\ell}{kQ}\right\rfloor .
\]
We have $c_0=0$ and $c_s=2^b$. Interpret $b$ fresh bits as a uniform
integer $J$ in $\{0,\ldots,2^b-1\}$ and take the unique $y_h$
with $c_{h-1}\le J<c_h$. This defines a stochastic matrix
$\widetilde P$. Each rounding error $c_\ell-2^bS_\ell/(kQ)$ lies in
$(-1,0]$. Subtracting two consecutive errors gives
\[
 \sum_y |\widetilde P(x,y)-P(x,y)|
 \le s\,2^{-b}\le km\,2^{-b}\le \frac1{LT},
\]
where the last step uses $2^b\ge b=kmTL$.
The $\ell^1$ norm of a signed row vector cannot increase under right
multiplication by a stochastic matrix. Applying this to the difference
of the two laws after each step adds at most $1/(LT)$ to their
$\ell^1$ distance. After $T$ steps the total discrepancy is at most
$1/L$. Together with the mixing bound this gives
$\sum_y|\widetilde P^T(x,y)-\pi(y)|\le 2/L$, as required.
\end{proof}

\subsection{Correctness and running time}\label{ss:time}
\begin{proof}[Proof of Theorem~\ref{thm:fpras}]
The exact cases are settled in Section~\ref{ss:estimate}. Otherwise,
at each of the $p$ stages we run the sampler of
Proposition~\ref{prop:sampler} independently $N$ times, using fresh
bits for each run. Lemma~\ref{lem:accuracy} gives the required
probability of success.

The algorithm takes its accuracy parameter as an integer $a=\lceil1/\eps\rceil$.
This suffices because $1/a\le\eps$ and $a\le1+1/\eps$. If the
tolerance is supplied as an arbitrary fraction $\eps=u/v$ with
$0<u\le v$, computing
$a=\lfloor(v+u-1)/u\rfloor$ takes time polynomial in the bit lengths
of $u$ and $v$. The algorithm uses only $a$ thereafter.

In the sampling case, $p,r,k\le m$. The formulas for $N,L,T$ and $b$
therefore bound both the number $pNT$ of sampler steps and the number
$pNTb$ of fair bits by polynomials in $m$ and $1/\eps$, on every run.

To compute the rank of a set, scan its elements in reverse input
order, keeping an element whenever it preserves independence.
This gives a maximal independent subset and uses at most $m$ oracle
calls. To find a closure, test which elements can be added without
increasing rank. This takes at most $m+1$ rank computations. Thus
testing the singletons, trying at most $m$ deletions per stage and
taking $r$ successive closures to form each initial flag all take
polynomial time.

Each sampler step tests at most $km^2$ ordered pairs across all levels,
with two closures per pair. A flag occupies $(r+1)m$ bits, so even
pairwise comparisons suffice to remove duplicates in polynomial time.
There are at most $km$ distinct flags in the row. The formulas for
$W_{ih},d_i,Q,n_h,S_\ell$ and $c_\ell$ thus require only polynomially
many arithmetic operations.

It remains to bound the bit lengths. Each $d_i$ sums at most $m$
positive weights, each at most $m!$. Since $S_s=kQ$, we have
\[
  2^b S_\ell\le 2^b kQ\le 2^b k(m\,m!)^k .
\]
As $m!\le m^m$, the row computations use $O(b+km\log m)$ bits per
integer. For the estimator, the integers $A_i-1$ for $2\le i\le r$ are
distinct and lie in $\{1,\ldots,m\}$, so their product divides $m!$.
By~\eqref{eq:stat} and Lemma~\ref{lem:stat}, $m!X_{e_j}$ is an
integer between $0$ and $r\,m!$. Hence all sample means have a common
denominator $D=N\,m!$, and each clipped ratio in~\eqref{eq:est}
can be written with denominator $rD$ and numerator between $D$ and
$rD$. Both integers in the resulting fraction for $\widehat b$ are
at most $(rD)^p$. They have polynomial bit length, as do all partial
sums and products. Ordinary binary arithmetic therefore gives the
claimed running time.
\end{proof}

\section{Acyclic orientations}\label{sec:graph}

Let $G=(V,E)$ be an undirected graph, with a separate label for each
edge. An orientation chooses one of the two orders of the endpoints
of each edge. A loop is a directed cycle, and two parallel edges
directed oppositely form a directed cycle of length two.
Following Oxley and Welsh~\cite[proof of Proposition~6.4]{OxleyWelsh02},
we form the cone $\hG=\cone(G)$ by adding a new vertex to $G$ and
joining it to every vertex in $V$.

The following identity is well known. It follows, for instance,
from Theorem~4.1 and Remark~6.1 of Benson, Chakrabarty and
Tetali~\cite{BCT10}. We give a direct proof by deletion and contraction.

\begin{proposition}\label{prop:cone}
Let $M$ be the cycle matroid of $\hG$. Then $A(G)=b(M)$.
\end{proposition}
\begin{proof}
Write $D$ for the set of edges from the new vertex to the vertices of
$G$, called spokes. For disjoint $C,S\subseteq E$, contract $C$ in
the cone and keep the labels in $S\cup D$. Denote the resulting
cycle matroid by $M(C,S)$. Contraction identifies vertices in each
component of $(V,C)$, retaining loops and parallel edges.

To see the rank description explicitly, assign a Boolean value to
each vertex and fix the new vertex at zero. Require equality at the
ends of every edge in $C$. Each component of $(V,C)$ has a free
Boolean value. For $X\subseteq S\cup D$, impose the additional
equalities in $X$. The drop in the base-two logarithm of the number
of assignments is the number of component mergers, hence the rank
of $X$ in $M(C,S)$. In particular a label is spanned precisely when
its equality already follows from those imposed.

Let $a(C,S)$ count the orientations of $S$ for which there is an
integer-valued function on $V$ constant on the components of $(V,C)$
and strictly increasing along every directed edge of $S$. We prove
$a(C,S)=b(M(C,S))$ by induction on $|S|$. For $S=\varnothing$
there is one orientation. The spokes form a parallel class for each
component of $(V,C)$, and one representative from each class forms a
basis. Only the least element of each class can occur in an NBC basis,
and these elements give the unique such basis.

Choose $e=uv\in S$ and put $S'=S\setminus\{e\}$. If $u,v$ are in
the same component of $(V,C)$, then both counts are zero. Otherwise
$e$ is a nonloop and is spanned by the spokes. Equation~\eqref{eq:dc}
expresses $b(M(C,S))$ as the sum of the counts for $M(C,S')$ and
$M(C\cup\{e\},S')$.

The orientation counts satisfy the same recurrence. Each orientation
counted by $a(C,S')$ admits at least one direction for $e$, and
admits both precisely when it is counted by $a(C\cup\{e\},S')$.
Indeed, given a feasible function with equal values at $u,v$, double
all values and add one on the component of either endpoint. This
preserves every strict inequality and realizes either direction.
Conversely, given two feasible functions with opposite signs for the
difference at $u,v$, take their sum with positive integer coefficients
chosen to cancel that difference. The resulting function satisfies
all the strict inequalities for $S'$ and the equality for $e$.
Induction now proves the identity.

Finally, $a(\varnothing,E)=A(G)$. A strictly increasing function
excludes directed cycles, and a topological ordering of an acyclic
orientation gives such a function. Taking $C=\varnothing$ and $S=E$
proves the proposition.
\end{proof}

\begin{proof}[Proof of Corollary~\ref{cor:ao}]
Apply Theorem~\ref{thm:fpras} to the cycle matroid of $\hG$, which
has $|E|+|V|$ elements. A set $X$ is independent exactly when for
each $e\in X$ the ends of $e$ are disconnected in $X\setminus\{e\}$.
We can perform these tests in polynomial time by computing the
reflexive transitive closure of the symmetric adjacency relation.
By Proposition~\ref{prop:cone}, the estimate $\widehat A=\widehat b$
has the required accuracy. Since each oracle
call takes polynomial time, the running time is polynomial in
$|V|+|E|$ and $1/\eps$.
\end{proof}

\section{A lower bound at rank four}\label{sec:lower}

We prove Theorem~\ref{thm:lower} for the weighted down-up walk on
complete flags of flats. Let $q$ be prime, let
$H=\mathbb F_q^2$, and let $a,b$ be two new elements.
The affine lines of $H$ are the sets $x=c$ and $y=sx+c$ for
$s,c\in\mathbb F_q$. Each has $q$ points. Two distinct points
determine a unique line, and $q+1$ lines pass through each point.

\subsection{The matroid}
Take the direct sum of the affine plane matroid on $H$ and the free
matroid on $\{a,b\}$, and truncate to rank four. In other words,
on the ground set $E=H\cup\{a,b\}$ let
\[
 \rk(S)=\min\{4,\rk_H(S\cap H)+|S\cap\{a,b\}|\},
\]
where $\rk_H(T)$ takes the values $0,1,2,3$ for $T$ equal to the empty set, a singleton,
a set of at least two collinear points, or a set containing three
noncollinear points, respectively. For each $T\subseteq H$,
$\rk_H(T)$ is the linear rank over $\mathbb F_q$ of the vectors
$(x,y,1)$ with $(x,y)\in T$. Adding the two free
elements preserves the rank axioms. Capping the rank at four also
preserves them, since any set that reaches the cap spans all elements.
Every pair of distinct elements has rank two, so the matroid is simple.
It has $m=q^2+2$ elements and rank four.

For sets of rank below four the cap does not change whether adding a
point raises the rank. Thus the proper nonempty flats are precisely
the following, with $x\in H$, $c\in\{a,b\}$ and $\ell$ an affine line.
\[
\begin{array}{cl}
 \text{Rank}&\text{Flats}\\ \hline
 1 & \text{all singletons}\\
 2 & \ell,\quad\{c,x\},\quad\{a,b\}\\
 3 & H,\quad\{c\}\cup\ell,\quad\{a,b,x\}.
\end{array}
\]
In particular a complete flag is specified by an incident point,
line and plane in this list.

\subsection{The probability of leaving a set of flags}
For $c\in\{a,b\}$ let $S_c$ consist of the flags with
\[
 F_2=\{c,x\},\qquad F_3=\{c\}\cup\ell,\qquad x\in\ell\subset H .
\]
The two sets are nonempty and disjoint. Choose one of them, say
$S_a$, with $\pi(S_a)\le1/2$. Given $F_2,F_3$ in this set, the two
possible first flats $\{a\}$ and $\{x\}$ have equal weight. We compute
the exit probability for each of the three choices of level using
\eqref{eq:gap-site}.

\emph{Level one.} The two flats defining the set are unchanged.

\emph{Level two.} If $F_1=\{a\}$, each replacement is $\{a,y\}$ for
some $y\in\ell$, so the flag walk stays in $S_a$. If $F_1=\{x\}$, the
candidates are $\{a,x\}$ and $\ell$. Their weights are $(q-1)/2$ and
$(q-1)/q$, respectively. The conditional probability of leaving in
the latter case is $2/(q+2)$.

\emph{Level three.} The candidates are the $q+1$ sets
$\{a\}\cup\ell'$ for lines $\ell'$ through $x$, and the single set
$\{a,b,x\}$. Only this last choice leaves $S_a$. The weights per
candidate in the two groups are
\[
 u=\frac{(q-1)(q^2-q+1)}{q+1},\qquad v=\frac{q^2-1}{3}.
\]
Thus the exit probability at this level is
\[
 \delta_q=\frac{v}{(q+1)u+v}
          =\frac{q+1}{3q^2-2q+4}\le\frac1{2q}.
\]
The inequality is equivalent to $(q-2)^2\ge0$.

Put $S=S_a$ and let $S^c$ be its complement in $\Fl(M)$. The
stationary probability of a transition from $S$ to $S^c$ is
$Q=\sum_{x\in S}\sum_{y\in S^c}\pi(x)P(x,y)$. Averaging over the
choice of level and the two possible first flats gives
\begin{equation}\label{eq:exit}
 \alpha=\frac{Q}{\pi(S)}
       =\frac13\left(\frac1{q+2}+\delta_q\right)<\frac1{2q}.
\end{equation}

\clearpage
\subsection{The gap and the mixing time}
We derive both bounds from~\eqref{eq:exit} using the standard
conductance arguments for the mixing time and the spectral gap
(see Levin and Peres~\cite[Theorems~7.4 and~13.10]{LP17}).

\begin{proof}[Proof of Theorem~\ref{thm:lower}]
For $f=\one_S$, the Dirichlet form $\ip{f}{(I-P)f}_\pi$ is $Q$ and
the variance is $\pi(S)(1-\pi(S))$. By~\eqref{eq:exit} and the
variational characterization in Section~\ref{ss:heat},
\[
 \operatorname{gap}(P)\le\frac{\alpha}{1-\pi(S)}<\frac1q .
\]
For the mixing bound, start a stationary trajectory and condition
on its initial flag lying in $S$. The initial law is then
$\nu=\pi(\cdot\mid S)$. Before conditioning, the probability of a
transition from $S$ to $S^c$ at any specified step is $Q$.
A union bound over $t$ steps and division by $\pi(S)$ give
$(\nu P^t)(S^c)\le t\alpha$. Hence
\[
 \norm{\nu P^t-\pi}_{\TV}\ge (\nu P^t)(S)-\pi(S)
 \ge \tfrac12-t\alpha>\tfrac14
 \qquad (0\le t\le q/2).
\]
Since $\nu P^t$ is a mixture of the laws $P^t(x,\cdot)$, at least
one starting flag has distance greater than $1/4$ at time $t$.
This proves the mixing bound. Primes are unbounded, so no bound
depending only on the rank is possible.
\end{proof}

\section*{Development of the paper and use of artificial intelligence}
On December 16, 2026, we submitted the first version of this paper
(\href{https://arxiv.org/abs/2612.26431v1}{arXiv:2612.26431v1}).
We gave an FPRAS for counting acyclic orientations of undirected
graphs by analyzing the weighted down-up walk
on complete flags of flats proposed by Leake, Lindberg and Oveis
Gharan~\cite[Section~1.4, Question~1]{LLO25}.

On December 17, 2026, Guo and Mousa~\cite{GM} submitted to arXiv
a proof that counting NBC bases of arbitrary matroids admits an FPRAS.
They analyzed a different Markov chain, the down-up walk on
NBC bases studied by Abdolazimi, Lindberg and Oveis Gharan~\cite{ALO}.

The result of Guo and Mousa led us to ask whether our technique for
graphs extends to arbitrary matroids. In this version, we show that
both our method for estimating deletion ratios from flags and our
spectral analysis of the flag walk carry over directly. Our proof
of Theorem~\ref{thm:fpras} is independent of theirs.

\medskip\noindent
The original proof for acyclic orientations was obtained by
Astra~6.3 in collaboration with Fable~5.2. We used OpenAI Codex to
extend the proof to matroids, construct the rank-four examples,
prepare the manuscript and develop the Lean certificate described
in Appendix~\ref{sec:lean}.

\clearpage
\appendix
\emergencystretch=2em
\section{The Lean certificate}\label{sec:lean}

The accompanying archive \texttt{lean-certificate.zip} contains the
Lean sources and verification instructions for this version.
The \href{https://github.com/marceloarenassaavedra/AcyclicOrientations}{project repository}
also contains the certificate for the original graph result. All names below
are in the namespace \texttt{AO}. The certificate uses finite sets
of labels. The structure \texttt{Rank} gives the rank axioms, and
\texttt{Minor} pairs such a rank function with the set of active labels.

\medskip\noindent\textbf{Counting.}
\texttt{Rank.b\_eq\_nbc} identifies the signed sum with the number of
bases avoiding all broken circuits for every injective numbering of
the labels. \texttt{Nbc.flag\_sum} identifies the same sum with the
total flag weight. The deletion bound is \texttt{Rank.b\_bound}
and the expectation identity is \texttt{Input.expected}.
The flag profile lists the increments in reverse order.

\medskip\noindent\textbf{Approximation.}
The theorem \texttt{Paper.nbc\_correct} proves the probability
guarantee of Theorem~\ref{thm:fpras} for every independence oracle
of a matroid and every ordering of its elements. Lean represents
the accuracy $\eps$ by a pair of integers $0<u\le v$ with
$\eps=u/v$. The algorithm \texttt{Paper.algorithm}
uses the input enumeration and the oracle to recover ranks by the
greedy algorithm (\texttt{Paper.rankOf\_eq}). The order defining
broken circuits occurs only in the target count.

The structure \texttt{Paper.Experiment} specifies the dimensions
$(p,N,T,b)$ of a Boolean tape and maps each tape to a numerator and
a denominator. In the exact cases all four dimensions are zero and
there is just one tape. Otherwise \texttt{Sampler.step} implements
one transition by integer comparisons on the list of distinct
candidates. The lemma \texttt{Sampler.step\_law} identifies its law
with the rounded row in Section~\ref{sec:sampler}.
The lemma \texttt{Input.output\_ok} identifies the rational output
with~\eqref{eq:est}. The predicate \texttt{Paper.Correct} states
that the denominator is positive on every tape and that at least
three quarters of the $2^{pNTb}$ tapes give relative error at
most $\eps$.

\medskip\noindent\textbf{Graphs.}
Proposition~\ref{prop:cone} is \texttt{Cone.cone\_count}.
The lemma \texttt{Cone.oracle\_eq} proves that the reachability
test implements the independence oracle of the cone.
The theorem \texttt{Paper.acyclic\_orientations\_correct} gives the
same approximation guarantee for the number of acyclic orientations.

\medskip\noindent\textbf{The weighted down-up walk on complete flags of flats.}
The formalization of Theorem~\ref{thm:walk} in \texttt{Discrete.flag\_gap}
uses the equivalent Poincar\'e inequality~\eqref{eq:gap-bound}.
For each prime $q$,
\texttt{Lower.rank\_four\_lower} constructs a simple matroid and
proves both bounds in Theorem~\ref{thm:lower}.
The proof builds the rank function from the listed flats and
identifies the incident triples with complete flags, preserving both
the weights and the fibres. The upper and lower bounds use the same
law \texttt{Flats.prob} and the same operator \texttt{Chain.heat}.
The predicate \texttt{Chain.Gap} with parameter $B$ is the
Poincar\'e inequality with constant $B$. The lower bound refutes
that inequality for $B=q$ and gives a starting flag at distance
greater than $1/4$ for each integer $t$ with $2t\le q$.
\texttt{Lower.no\_rank\_bound} rules out every proposed bound
on mixing time as a function of the rank.

The running-time arguments in Sections~\ref{ss:time}
and~\ref{sec:graph} are outside the scope of the Lean certificate.


\clearpage
\begin{thebibliography}{99}
\setlength{\itemsep}{.5\baselineskip}

\bibitem{ALO}
D.~Abdolazimi, K.~Lindberg and S.~Oveis Gharan,
\href{https://arxiv.org/abs/2305.03307}{\emph{On optimization and counting of non-broken bases of matroids}},
arXiv:2305.03307, 2023.

\bibitem{AFW95}
N.~Alon, A.~Frieze and D.~Welsh,
\href{https://doi.org/10.1002/rsa.3240060409}{\emph{Polynomial time randomized approximation schemes for Tutte--Gr\"othendieck invariants: The dense case}},
Random Structures Algorithms \textbf{6} (1995), 459--478.

\bibitem{BCT10}
B.~Benson, D.~Chakrabarty and P.~Tetali,
\href{https://doi.org/10.1016/j.disc.2010.01.002}{\emph{$G$-parking functions, acyclic orientations and spanning trees}},
Discrete Math. \textbf{310} (2010), 1340--1353.
\href{https://arxiv.org/abs/0801.1114v3}{arXiv:0801.1114v3}.

\bibitem{BL21}
P.~Br\"and\'en and J.~Leake,
\href{https://arxiv.org/abs/2110.00487v2}{\emph{Lorentzian polynomials on cones and the Heron--Rota--Welsh conjecture}},
arXiv:2110.00487v2, 2021.

\bibitem{CL26gap}
X.~Chen and K.~Liu,
\href{https://arxiv.org/abs/2609.19514}{\emph{Spectral gap of down-up walks via trickle-down: A simplified and sharpened analysis}},
arXiv:2609.19514, 2026.

\bibitem{GM}
H.~Guo and G.~Mousa,
\href{https://arxiv.org/abs/2612.28979v1}{\emph{An FPRAS for no-broken-circuit bases of matroids}},
arXiv:2612.28979v1, December 17, 2026.

\bibitem{Her98}
D.~S.~Herscovici,
\href{https://doi.org/10.1023/A:1008615111070}{\emph{Minimal paths between maximal chains in finite rank semimodular lattices}},
J. Algebraic Combin. \textbf{7} (1998), 17--37.

\bibitem{LLO25}
J.~Leake, K.~Lindberg and S.~Oveis Gharan,
\href{https://doi.org/10.1109/FOCS63196.2025.00097}{\emph{Optimal trickle-down theorems for path complexes via $\mathcal C$-Lorentzian polynomials with applications to sampling and log-concave sequences}},
Proc. 66th IEEE Symp. Foundations of Computer Science, 2025, 1857--1870.
Full version \href{https://arxiv.org/abs/2503.01005v3}{arXiv:2503.01005v3}.
Section and result numbers refer to the full version.

\bibitem{LP17}
D.~A.~Levin and Y.~Peres,
\href{https://doi.org/10.1090/mbk/107}{\emph{Markov Chains and Mixing Times}},
2nd ed., with contributions by E.~L.~Wilmer, American Mathematical
Society, Providence, RI, 2017.

\bibitem{Linial86}
N.~Linial,
\href{https://doi.org/10.1137/0607036}{\emph{Hard enumeration problems in geometry and combinatorics}},
SIAM J. Algebraic Discrete Methods \textbf{7} (1986), 331--335.

\bibitem{OxleyWelsh02}
J.~Oxley and D.~Welsh,
\href{https://doi.org/10.1017/S0963548302005175}{\emph{Chromatic, flow and reliability polynomials: The complexity of their coefficients}},
Combin. Probab. Comput. \textbf{11} (2002), 403--426.

\bibitem{Rota64}
G.-C.~Rota,
\href{https://webhomes.maths.ed.ac.uk/~v1ranick/papers/rota1.pdf}{\emph{On the foundations of combinatorial theory. I. Theory of M\"obius functions}},
Z. Wahrscheinlichkeitstheorie verw. Gebiete \textbf{2} (1964), 340--368.
\end{thebibliography}
\end{document}